# Building Corner and Facade Effects on Medium-Wave Magnetic Field Responses near a High-Rise Building: Implications for Magnetic-Field-Based RF Energy Harvesting

Eiichi Shoji*

Advanced Materials Innovation & Monozukuri Lab, University of Fukui, 3-9-1 Bunkyo,

Fukui 910-8507, JAPAN

*Email: shoji@u-fukui.ac.jp, phone: +81-776-27-8076

## Abstract

Local magnetic-field responses to medium-wave broadcast signals near a 13-story high-rise building (58.5 m) are investigated using HOOPRA, an RF energy harvester with an 80 cm diameter loop antenna. Rectified open-circuit resonance voltage (RV) is measured versus rotation angle (RA) at four corners and seven facade locations for 927 and 864 kHz broadcast signals from different directions. Maximum responses occur at RA $\approx 45°$ at corners and RA $\approx 90°$ at facades, except at one corner for 927 kHz (approximately 30°). These regularities, termed the building corner effect and building facade effect, correspond to horizontal magnetic-field response axes perpendicular to the outward corner bisector and parallel to the facade, respectively. Measured corner directions deviate substantially from direct-wave predictions. At 927 kHz, the maximum RV reaches 8.9 V, exceeding the open-environment estimate of 1.6 V at the same distance. Maximum RV distributions differ between signals, with larger incident-side corner responses; opposite-side corners yield 3.9–5.6 V across the two signals. A passive magnetic-field reconstruction model is proposed, linking building-scale excitation by incident vertical electric fields to local magnetic-field formation around induced vertical RF currents. These findings emphasize the importance of antenna location and orientation for magnetic-field-based RF energy harvesting in urban environments.

# 1. Introduction

RF energy harvesting utilizes ambient electromagnetic energy [1–3]. Most studies have focused on GHz-range signals, including Wi-Fi and mobile communications, or on UHF broadcast signals [4,5]. In contrast, medium-wave radio broadcasting uses transmitters with powers ranging from several kilowatts to several hundred kilowatts, and ground-wave propagation provides wide-area coverage. The author's earlier work on HOOPRA demonstrated battery-free reception of medium-wave broadcasts and examined its geographical coverage for disaster resilience [6,7]. Related technological developments in flexible magnetic-field energy harvesting, radio wave power generation, and multi-loop antennas have resulted in three Japanese patents [8–10]. The author previously investigated the relationship between transmitter distance and harvested voltage using HOOPRA, a magnetic-field-based RF energy harvesting device equipped with a loop antenna [11]. During these field measurements, substantial variations in voltage were observed with antenna location and orientation near buildings, even at approximately equal distances from the transmitter. These observations cannot be explained solely by transmission power and distance and motivate an investigation of the interactions between incident electromagnetic fields and buildings.

Classical treatments of electromagnetic fields near conducting interfaces include the work of Zenneck and Sommerfeld [12,13] and the subsequent studies of Norton on propagation over the Earth's surface [14–16]. Later treatments of stratified media and lateral electromagnetic waves provide a broader theoretical context for propagation near material boundaries [17,18]. For regional field-strength assessment, the ITU handbook and Recommendation ITU-R P.368 provide methods for estimating ground-wave field strengths over specified propagation paths [19,20]. These regional propagation descriptions do not explicitly resolve the local magnetic-field response directions around individual buildings. In practical broadcasting applications, metallic structures such as towers and power transmission lines near transmitters are known to reradiate medium-wave signals and distort the radiation patterns of transmitting antennas [21,22]. Kavanagh and Balmain measured scattered magnetic fields near a 13-story building and evaluated detuning [23]. Whereas these studies focused on broadcast reradiation and its mitigation, this study examines local magnetic-field response directions at corners and facades for RF energy harvesting. Meanwhile, general RF propagation theory addresses propagation loss and interactions with obstacles [24], and the effects of buildings in urban environments are generally treated in terms of reflection, scattering, absorption, and shielding [25]. However, high-rise buildings are not merely dielectric walls but possess large-scale three-dimensional conductive structures comprising columns, beams, reinforcing bars, and other metallic components. The interaction between buildings and incident electromagnetic fields is an electromagnetic phenomenon governed by Maxwell's equations and involves the scattering of electromagnetic fields associated with currents induced in conductive structures [26,27]. In particular, medium-wave broadcast signals are predominantly vertically polarized, and their vertical electric-field components may excite conductive structural members arranged vertically within buildings, such as columns and reinforcing bars. Time variations in the incident magnetic field may also induce currents in the conductive structure of a building. An important consideration here is that individual columns should not be treated as independent antennas; instead, the entire building should be regarded as a distributed conductive structure in which columns, beams, reinforcing bars, and other structural members are interconnected or electromagnetically coupled. When the entire building is passively excited by the incident electromagnetic field, resulting in the formation of RF currents in vertical conductive structural members, azimuthal horizontal magnetic fields are formed around these currents under the quasistatic approximation based on the Biot–Savart law [26].

In this study, magnetic-field reradiation refers to the formation of additional magnetic fields associated with RF currents induced in the conductive structure of a building by incident medium-wave electromagnetic fields. The resulting reradiated magnetic fields correspond to the magnetic-field component of the scattered field, which includes both the radiative and local near-field components. This terminology emphasizes the magnetic-field component relevant to RF energy harvesting and does not imply a new electromagnetic scattering mechanism. The novelty of this study lies in the systematic measurement of the directional characteristics and response magnitudes around an actual high-rise building and the identification of regularities associated with its corners and facades. The author previously reported local electromagnetic-field reconstruction in the rock structures of the Nanatsuo quarry [28]; this study extends that perspective to high-rise buildings. The directional regularities characteristic of building corners and facades are termed the building corner effect and building facade effect, respectively.

The University of Fukui site provides two medium-wave broadcast signals arriving from substantially different directions: NHK Fukui Radio 1 (JOFG, 927 kHz, 5 kW) from the south-southeast and Fukui Broadcasting Corporation (FBC) (JOPR, 864 kHz, 5 kW) from the northeast. The rotation-angle dependence of the resonance voltage RV of HOOPRA was measured at four corners and seven facade locations around General Research Building I. The analysis distinguishes the rotation angles RA corresponding to maximum and minimum responses from the maximum resonance voltage $\mathrm{RV}_{\mathrm{max}}$ at each location. RV is a comparative output-voltage indicator of the receiving system, not an absolute measure of magnetic-field strength. The identical measurement locations around the same building permit the two incident directions to be compared while keeping the local geometry fixed. The analysis of the RA–RV curves therefore separates the principal response directions from the maximum output voltages, rather than interpreting changes in voltage as changes in direction. This approach also avoids treating the rectified output voltage as a calibrated measurement of absolute magnetic-field strength.

The first objective is to clarify whether local magnetic-field response directions at building corners and facades are more strongly associated with the arrival directions of broadcast signals or with local building geometry. In particular, the study examines whether common directional regularities can be identified for two signals arriving from different directions and considers the relative roles of incident and reradiated fields. The second objective is to compare the spatial distributions of $\mathrm{RV}_{\mathrm{max}}$ for the two broadcast signals and examine the relationship between incident-field conditions and the excitation state of the entire building. Here, the factors governing magnetic-field response directions are distinguished from those governing voltage response magnitudes at individual locations. The third objective is to develop a passive magnetic-field reconstruction model that provides a unified explanation of these observations. The model focuses on excitation of the conductive framework by the vertical electric fields of incident medium-wave broadcast signals and the formation of azimuthal horizontal magnetic fields associated with RF currents in vertical conductive structural members. Magnetic induction is also considered, and the excitation mechanism cannot be uniquely determined from the observed directional characteristics alone. Finally, implications for optimizing antenna locations and orientations in medium-wave RF energy harvesting are examined.

# 2. Methods

## 2.1. Building under Investigation

The building investigated was General Research Building I, a 13-story high-rise building on the Bunkyo Campus of the University of Fukui, Fukui City, Japan (Figures 1(a) and 2). It comprises a steel-reinforced concrete (SRC) west wing (existing building, southwest, Points A and C) and a steel-frame east wing (extension, northeast, Points E and G). According to the design documents, the east wing uses concrete-filled square steel tube columns (750 × 750 mm) and H-shaped main beams (H-1000 × 350 mm). In both wings, the columns and beams constitute the structural framework of the entire building, and metallic members such as structural steel and reinforcing bars form vertical conductive structures extending from the foundation to the rooftop. The exterior walls are precast concrete curtain walls with a tiled finish. Thus, in addition to construction materials such as concrete, the building is a large-scale three-dimensional structure containing numerous metallic structural members.

According to the lightning protection system drawings for the west wing, the aluminum coping along the rooftop perimeter serves as the rooftop air-termination conductor, and the individual coping sections are electrically interconnected. In addition, the three down conductors are connected to the structural steel columns at the rooftop and basement levels, with their lower ends connected to copper grounding plates. The down conductors are located near Point A, on the west-wing side of the expansion joint along the northwest facade (near Point H), and near the middle of the southeast facade (near Point J). In contrast, the east wing employs a grounding system utilizing its structural steel columns, and the lightning protection system documents do not indicate any direct electrical connection between the lightning protection system of the west wing and the grounding system of the east wing. However, these electrical connection arrangements in the lightning protection systems do not directly determine the RF current paths within the building or whether electromagnetic coupling occurs between the two wings in the medium-wave band.

A central expansion joint permits passage between the wings on every floor, although the beams are structurally discontinuous. A SUS304 stainless steel expansion joint cover extends along the exterior to the rooftop. The electrical continuity between the cover sections and between the wings through the cover has not been verified.

Each wing measures 18 × 36 m between column centerlines, with a 3.6 m wide central expansion joint, giving a longitudinal dimension of 75.6 m. The overall external dimensions are approximately 20 × 77 m, and the building height is approximately 58.5 m. The longitudinal axis is oriented northeast–southwest; the facades are designated northwest, southeast, northeast, and southwest (Figure 1(a)). The collective arrangement of the vertical columns, beams, reinforcing bars, and exterior metallic components is considered as a distributed conductive structure rather than a single continuous conductor or a set of independent antennas.

## 2.2. Broadcast Signals under Investigation

Two medium-wave broadcast signals were investigated: NHK Fukui Radio 1 (JOFG, 927 kHz, 5 kW) from the Geba transmitting station, Fukui City, approximately 4.36 km south-southeast of the building, and FBC AM radio (JOPR, 864 kHz, 5 kW) from the Maruoka transmitting station, approximately 8.18 km northeast (Figure 1(b)). Equal transmission powers do not imply equal incident field strengths. Their wavelengths are approximately 323 and 347 m, respectively; the building height corresponds to approximately 0.18 and 0.17 of these wavelengths. The building is therefore not electromagnetically negligible in the medium-wave band.

Measurements were conducted between 19:00 and 21:00 on November 29 and 30, 2025, yielding 22 measurement datasets (11 locations per broadcast signal). The JOPR measurements preceded the suspension of operations at the Maruoka station on March 16, 2026.

Given the short propagation distances, ground waves are considered the predominant incident component.

## 2.3. Measurement Equipment and Methods

Magnetic-field responses were measured using HOOPRA [11], equipped with an 80 cm diameter loop antenna in a vertical plane and a rotation mechanism about the vertical Z-axis. A rotating base incorporating a 12-bit magnetic angle sensor (AS5600) provided the RA. The LC resonant circuit was tuned to the target frequency at each measurement point, and its tuning conditions were fixed during rotation. The RF output was rectified using a bridge circuit comprising four D311A diodes, and the DC voltage and RA were recorded simultaneously using a GL980 data logger (Graphtec). Following [11], the rectified open-circuit voltage under LC resonance is termed the resonance voltage (RV). No external load was connected, thereby avoiding load-dependent changes in tuning, effective Q factor, and rectifier operation. Here, resonance refers to the receiving circuit, not the building. Because the voltage response of the LC and rectifier circuits need not be linear with magnetic-field strength, RV is a comparative indicator of the harvested voltage, not an absolute field-strength or power measurement.

At the building corners, HOOPRA was positioned along the outward bisector of each corner such that, at $RA = 45°$, the shortest distance between the building corner and the circumference of the 80 cm diameter loop antenna was 2.5 m (2.9 m to the center of the loop). At the building facades, HOOPRA was positioned such that when the loop plane was oriented at 90° to the wall surface, the distance between the nearest edge of the loop and the wall surface was 2.0 m (2.4 m to the center of the loop). However, because the installation distances from the building differed between the corners and facades, this difference in distance must also be considered when comparing their $RV_{max}$ values. At each measurement point, the installation position of HOOPRA and height of the loop center were kept fixed, and the rotation angle (RA) obtained from the angle sensor and RV were recorded simultaneously while rotating the loop antenna about the Z-axis. Representative measurement configurations are shown in Figure 3.

The geometrical circumference of the 80 cm diameter loop is approximately 2.51 m, less than 1% of the wavelength of either broadcast signal. According to Faraday's law [26], the induced voltage reflects the time variations in the magnetic flux through the loop aperture. For an approximately uniform field, it corresponds to the horizontal component normal to the vertical loop plane [29–31]; near buildings, it reflects the flux distribution over the finite aperture. The measured rotation-angle dependence is termed the RA–RV characteristic. The maximum RV over RA = 0°–180° is defined as $RV_{max}$. The angles of maximum and minimum RV characterize directional responses, whereas $RV_{max}$ provides a comparative indicator of spatial response magnitudes.

## 2.4. Measurement Points

The 11 measurement points (Figure 1(a)) comprised corners A, C, E, and G, and facade locations B, D, F, H, I, J, and K. Points D and H lie directly in front of the expansion joint on the southeast and northwest facades, respectively, permitting a comparison with locations along the structural framework. Structural discontinuity does not imply RF current discontinuity because electromagnetic coupling can occur. Point I is on the northwest facade, and Points J and K are on the southeast facade. Both signals were measured at each point.

## 2.5. Definition of Rotation Angle

RA is defined relative to the building geometry ($\theta$ in Figure 1(a)). At the corners, RA = 0° denotes a loop plane parallel to the wall on the left when facing the corner, with clockwise rotation viewed from above defined as positive. At RA = 45°, the loop plane contains the outward corner bisector and forms a 45° angle with each wall; at RA = 90°, it is parallel to the other wall. At facades, RA = 0° denotes a loop plane parallel to the wall, with the same positive rotation convention; at RA = 90°, the loop plane is perpendicular to the wall.

Rotation by 180° reverses the polarity of the induced voltage of an ideal loop without changing its amplitude. Because RV is rectified, RA and RA + 180° are equivalent in principle; thus, the interval 0°–180° covers the horizontal directional response.

Consider ideal conditions under which the horizontal magnetic field within the loop aperture is approximately uniform, and the directional characteristics of the loop antenna can be described in terms of the magnetic-field component normal to the loop plane. Under these conditions, if a horizontal magnetic-field component in a single direction is dominant, the induced voltage reaches its maximum amplitude when the normal to the loop plane coincides with the magnetic-field direction and its minimum amplitude when the loop plane is parallel to the magnetic-field direction. Furthermore, even when multiple horizontal magnetic-field components with different directions and phases are superimposed, the squared amplitude of the induced voltage in the loop antenna can be expressed as a sinusoidal function of twice the rotation angle RA (2RA) with a constant term. Therefore, under these ideal conditions, except in the degenerate case of an angle-independent response, the maximum and minimum response directions are separated by 90°, regardless of the amplitude ratios or phase differences between the magnetic-field components. The superposition of multiple magnetic-field components changes the orientation of the principal axis corresponding to the maximum response and the depth of the minimum response. In particular, when two nonzero orthogonal components of the horizontal magnetic field have a phase difference other than an integer multiple of 180°, the resultant magnetic field becomes elliptically polarized, and the minimum response may be nonzero. Furthermore, if the output voltage RV of the rectifier circuit increases monotonically with the amplitude of the induced voltage and the tuning conditions of the receiving circuit remain constant during rotation, the nonlinearity of the rectifier circuit does not alter the RA values corresponding to the maximum and minimum responses.

Near actual buildings, the combined incident and reradiated fields may be nonuniform over the 80 cm aperture, so the RA–RV response may depart from the ideal characteristic. The maximum and minimum directions were therefore determined from the measured curves without imposing a 90° separation. Such deviations alone do not establish spatial nonuniformity or a specific electromagnetic mechanism.

## 2.6. Measurement Procedure

The mounting base was 1.5 m above ground at all measurement points. Each rotational measurement was completed over a short period to minimize temporal signal variations. Two or three rotations were performed at each point; the maximum and minimum response angles and $RV_{max}$ were checked for substantial differences between repetitions. Representative records with minimal external disturbances were selected for analysis. Both signals were measured using the same antenna position and orientation reference at each location, with HOOPRA tuned separately to the respective frequency.

The RA = $0°$ orientation was established by adjusting the distances from both edges of the loop to the reference wall until they were equal. The ground position and angular reference at each point were reproduced for both broadcast signals.

The maximum and minimum response directions were approximately determined from the shapes of the measured RA–RV curves without applying any correction based on the assumption that these directions were separated by exactly 90°. In addition to the resolution of the angle sensor, uncertainties arise from factors such as the tripod placement during outdoor measurements, vertical alignment of the rotation axis, establishment of the angular reference relative to the wall surface, voltage fluctuations during measurements, and flatness of the curves near their peaks. Because the angular measurement uncertainty associated with these factors was not quantitatively evaluated in this study, specific physical significance was not attributed to differences of a few degrees; instead, attention was focused on the directional characteristics exhibited by the overall curves.

In preparing this manuscript, generative AI tools (ChatGPT and Claude) were used to assist with translation from Japanese and language editing. The author designed the study, conducted the field measurements, analyzed the data, and reviewed and revised all text. The author takes full responsibility for the content and conclusions of this article.

# 3. Results and Discussion

## 3.1. Directional Characteristics of Magnetic-Field Responses at Building Corners

Figures 4 and 5 show the RA–RV characteristics obtained for JOFG at 927 kHz and JOPR at 864 kHz, respectively. At all four corners, the RV exhibited a clear directional dependence on the RA. For JOFG at 927 kHz, the RV reached its maximum at RA $\approx 45°$ at Points C, E, and G, whereas at Point A, the maximum occurred at a smaller RA of approximately 30°. For JOPR at 864 kHz, the maximum responses were concentrated around RA ≈ 45° at all four corners, Points A, C, E, and G. At RA = 45°, the loop plane forms an angle of 45° with each of the two walls forming the corner and contains the outward bisector extending from the corner toward the exterior of the building. Therefore, the maximum RV at RA ≈ 45° is consistent with the interpretation that the principal direction of the horizontal magnetic-field response near the corner is nearly perpendicular to the outward bisector of the corner. At Points C, E, and G, the minimum RV occurred at RA ≈ 135° at both frequencies. The angular difference between the RA values corresponding to the maximum and minimum RV was approximately 90°, consistent with the fundamental directional characteristics of the loop antenna described in Section 2.5.

Point A exhibited somewhat different characteristics from the other corners. For JOFG at 927 kHz, the maximum and minimum response directions were approximately 30° and 120°, respectively, indicating that both directions tended to shift toward smaller RA values compared with those at the other corners. For JOPR at 864 kHz, however, the maximum response direction was RA ≈ 45°, exhibiting directional characteristics generally consistent with those at the other corners. Because the curve is relatively flat near its maximum, there is uncertainty in determining the maximum response direction. However, Figure 4 shows that not only the maximum response but also the relatively distinct minimum response occurred at a smaller RA, indicating a difference from the other corners in the directional characteristics of the overall curve. Furthermore, because differences in both the maximum and minimum response directions were observed between JOFG and JOPR at Point A, the local directional characteristics may be influenced not only by the geometry of the building corner but also by the superposition of the incident magnetic field and the reradiated magnetic field associated with the building, as well as by their relative amplitudes and phases. Because both broadcast signals were measured at the same installation position and the local geometry of the building was identical in both measurements, it is difficult to explain this difference between the two broadcast signals solely in terms of building geometry.

The near-common directions for the two signals with different arrival directions suggest that building-induced magnetic fields play an important role. From the perspective of magnetic-field-based

RF energy harvesting, the phenomenon in which the principal response axis of the local horizontal magnetic field near a convex building corner is nearly perpendicular to the outward bisector, with the loop antenna exhibiting a maximum response near RA = 45°, is termed the building corner effect. The observations establish directional regularity, not a unique excitation mechanism: the incident and reradiated fields and the induced RF currents were not separately measured.

## 3.2. Directional Characteristics of Magnetic-Field Responses at Building Facades

At all seven facade locations (Points B, D, F, H, I, J, and K), the maxima of RV were concentrated around RA ≈ 90° for both JOFG and JOPR (Figures 4 and 5), despite differences in their arrival directions and small variations in the individual peak positions.

At RA = 90°, the loop plane is perpendicular to the wall, and its horizontal normal is parallel to the wall. Consequently, the measured maxima are consistent with a principal horizontal magnetic-field response axis parallel to the facade. Together with the corner results, this indicates a common geometric feature: the principal response axes tend to follow the building perimeter.

The minima occurred near RA = 0° and 180°, when the loop plane was parallel to the wall. The separation of approximately 90° between the maximum and minimum responses agrees with the fundamental loop directional characteristics.

If the directly incident magnetic field alone governed the local response, different transmitter azimuths would produce different maximum response angles relative to a given wall. Instead, the common maximum of approximately 90° was maintained on different facades for both broadcast signals. The phenomenon in which the principal response axis of the local horizontal magnetic field near a building facade is nearly parallel to the wall surface, with the loop antenna exhibiting a maximum response near RA = 90°, is termed the building facade effect.

At Point B, the building facade includes a glazed surface, and no major vertical column is located immediately in front of HOOPRA. Nevertheless, a clear maximum response was obtained at RA ≈ 90°, as at the other facade measurement points. Furthermore, Points D and H are located directly in front of the expansion joint, where the beams of the west and east wings are structurally discontinuous, with no column directly in front of either measurement point. Despite these structural conditions, the maximum responses for both broadcast signals similarly occurred at RA ≈ 90°. These results indicate that the directional regularity at building facades is not determined solely by the presence of a particular vertical column directly in front of the loop antenna. However, the observation of similar directional characteristics at Points D and H alone does not allow the RF current paths through the expansion joint or the electrical connection conditions between the two wings to be identified. The mechanism underlying these directional characteristics is discussed in Section 3.4.

Although the response directions were similar, $RV_{max}$ varied with the measurement location and broadcast signal. Section 3.3 examines the distinction between directional regularity and spatial variation in the voltage response.

## 3.3. Arrival Directions of Broadcast Signals and Local Magnetic-Field Responses

For vertically polarized ground waves in the absence of buildings, the horizontal magnetic field is perpendicular to the propagation direction, and the loop plane at maximum response contains the transmitter direction. The author previously confirmed this relationship for JOFG in an open environment [28]. The near-common corner and facade response directions observed here provide a basis for testing the applicability of the direct-wave prediction near the building.

The rotation angle expected to maximize RV for the direct wave alone in the absence of the building is termed the expected direct-wave RA. Let $\theta_{TX}$ be the transmitter azimuth measured clockwise from true north, and $\theta_{wall}$ the azimuth along the reference wall at RA = 0° (Section 2.5). Accounting for the 180° periodicity of the loop, the expected direct-wave RA is $(\theta_{TX} - \theta_{wall}) \bmod 180°$. The transmitter azimuths were calculated from geographical coordinates as approximately 154.7° (JOFG) and 53.8° (JOPR). The longitudinal building azimuth was estimated as 47.1°, the mean of the azimuths of the two long sides (47.0° and 47.2°); the transverse azimuth was approximated as 137.1°. The expected direct-wave RA values were therefore approximately 108° and 7° for JOFG and JOPR, respectively, along the southeast and northwest facades, and approximately 18° and 97° along the southwest and northeast facades. The corresponding reference walls were also used at the corners. At the corners, the measured maxima differed by several tens of degrees from the direct-wave predictions for both frequencies. At Points B and F for JOFG and Points D, H, I, J, and K for JOPR, the expected direct-wave RA (18° and 7°, respectively) was closer to the measured minimum near 0° than to the maximum near 90°. In particular, the predicted and measured maximum orientations for JOPR along the longitudinal facades were almost orthogonal. In contrast, the expected direct-wave RA for JOFG along the long facades and JOPR along the short facades was relatively close to the measured maximum. The direct and building-induced contributions cannot be distinguished from these latter directional characteristics alone. However, at every measurement point, the measured maximum differed substantially from the direct-wave prediction for at least one of the two signals. Thus, the local response cannot be explained solely by the directly incident magnetic field.

Furthermore, in a previous study [11], RV was measured in open environments unaffected by buildings after rotating HOOPRA to determine the maximum response direction, and an empirical relationship between the distance D from the transmitter and RV was obtained for JOFG, as $RV = a/(bD^{0.5} + cD^{1.8})$. Using the coefficients for the 80 cm diameter HOOPRA ($a = 17.9$, $b = 1.72$, and $c = 0.54$) and the distance from the transmitter to the building investigated in this study (D = approximately 4.36 km), RV in an open environment at the same distance, with HOOPRA oriented in the maximum response direction, was estimated to be approximately 1.6 V. In contrast, the $RV_{max}$ values measured near the building for JOFG ranged from approximately 5.3 to 8.9 V at nine measurement points, excluding Point H (approximately 1.9 V) and Point I (approximately 2.2 V). In particular, the values at Points C and E reached approximately 8.6 and 8.9 V, respectively. Because RV is an output voltage obtained through the LC resonant circuit and the rectifier circuit and is not necessarily linearly proportional to the magnetic-field strength, ratios of RV cannot be directly converted into ratios of magnetic-field strength. Furthermore, this comparison is based on values estimated using the previously reported empirical equation, and the measurement dates and locations differ. The empirical estimate may incorporate variations among locations and differences in the original field measurement conditions. Nevertheless, considering both the $RV_{max}$ values of 5.3–8.9 V obtained at many measurement points near the building, compared with the estimated value of approximately 1.6 V in an open environment, and the substantial differences between the maximum response directions and the expected direct-wave RA at numerous measurement points, the observed results are difficult to explain solely in terms of the directly incident wave. These results are consistent with the possibility that the reradiated magnetic field associated with RF currents induced in the conductive structure of the building contributes substantially to local magnetic-field responses near the building and may become dominant under certain measurement conditions.

Figure 6 shows the $RV_{max}$ at the 11 measurement points for both signals. Each circle area is proportional to $RV_{max}$, using the same scale without normalization. Because the incident field strengths and propagation conditions of the two signals are different, the comparison concerns spatial patterns within each frequency, rather than absolute magnetic-field strengths or absolute differences between the two frequencies.

For JOPR at 864 kHz, the largest responses were concentrated at the northeastern end, corresponding to the incident side: $RV_{max}$ was approximately 8.2, 6.7, and 6.8 V at Points E, F, and G, respectively. At the opposite end, Point B yielded approximately 4.1 V compared with 6.7 V at Point F. Points D, H, I, J, and K exhibited smaller responses. The association between the incident side and relatively large responses suggests an influence of incident-field conditions on the excitation state of the building.

For JOFG at 927 kHz, the spatial distribution differed: Points C and E exhibited approximately 8.6 and 8.9 V, respectively, and Point B approximately 7.2 V. Points J, D, F, K, and G gave approximately 5–6 V, whereas Points H and I on the northwest facade, opposite the incident side, yielded approximately 1.9 and 2.2 V. Even at H and I, the maximum direction was RA $\approx 90°$. The expected direct-wave RA for JOFG at these points is approximately 108°, which is relatively close to the measured maximum; therefore, the incident and reradiated components cannot be separately quantified from the directions alone.

Point H also yielded the smallest $RV_{max}$ for JOPR (approximately 1.9 V). Although H lies in front of the expansion joint, Point D at the same joint on the southeast facade yielded approximately 5.7 V for JOFG, which is comparable to the other points along that facade. The expansion joint alone therefore cannot explain the small response at H. For JOFG, the rear-side location of H and I should first be considered, with possible additional effects of the structural discontinuity. The coincidence of $RV_{max} \approx 1.9$ V for both signals at H is not sufficient evidence of a specific electromagnetic mechanism. Both signals nevertheless maintained the facade directional regularity there.

The lightning protection system drawings for the west wing confirmed the presence of a down conductor on the west-wing side near Point H. However, similar down conductors are also present near Points A and J, and their presence alone cannot explain the small $RV_{max}$ at Point H. The contrast between Points D and H, both situated directly in front of the joint, suggests that, in addition to the spatial relationship between the arrival direction relative to the building and the measurement location, structural discontinuities at the expansion joint, the arrangement of conductive members, the RF current distribution, and the superposition of surrounding magnetic-field components may influence local response magnitudes. However, because the RF current distribution near the expansion joint was not directly measured in this study, the specific cause of the reduced response magnitude at Point H cannot be identified. This aspect requires further investigation through additional measurements along the building facade, including the vicinity of the expansion joint, while also considering the relationship between the conductive structure near the joint, including the metallic expansion joint cover, and the local RF current distribution.

The persistence of the facade directional regularity at Points H and I, including for JOPR where the expected direct-wave RA is only approximately 7°, motivates consideration of three-dimensional excitation of the building rather than only local interaction with a wave propagating along the ground surface. The rainfall model previously proposed for medium-wave electromagnetic-field reconstruction in an underground quarry of Shakudani stone [28] may be extended to high-rise buildings. In addition to horizontal ground-wave propagation, the rainfall model also considers the possibility of a vertically downward propagation component from above. This picture describes spatially distributed electromagnetic fields coupling with conductive members over the entire building, as if rain were falling on it. Coupling of the spatially distributed vertical electric field $E_z$ with vertical conductive members may produce RF currents on both the incident and rear sides, with the associated horizontal magnetic fields contributing to the local response.

Building-scale excitation does not imply uniform current amplitudes or phases. The different spatial distributions for the two signals are consistent with different excitation conditions; however, the influence of the arrival direction cannot be isolated because the frequency, propagation distance, incident field strength, and propagation conditions also differ.

JOFG arrives approximately 18° from the normal to the southeast facade, so its incidence geometry is nearly symmetric with respect to the west and east wings. Corresponding corners on the two sides of the expansion joint showed similar $RV_{max}$ values: 8.6 and 8.9 V at C and E, and 5.6 and 5.3 V at A and G, respectively. This similarity is noteworthy because the west and east wings have different structural systems (SRC and steel frame). It suggests that incident-field conditions and measurement geometry, rather than structural type alone, influence the spatial response patterns. However, geometrical similarity does not establish identical RF current amplitudes or phases in both wings. The large JOPR responses at the east-wing end should likewise be considered in relation to its northeastern arrival direction rather than attributed solely to the structural type.

For both signals, the incident-side corners (C and E for JOFG; E and G for JOPR) exhibited $RV_{max}$ of approximately 6.8–8.9 V, exceeding the approximately 3.9–5.6 V at the opposite-side corners (A and G for JOFG; A and C for JOPR). Thus, the larger incident-side corner voltage response was a common spatial feature, even though the incident sides differed.

Furthermore, a comparison of $RV_{max}$ between the building corners and facades shows that, for JOFG, the values of approximately 8.6 and 8.9 V obtained at Points C and E, respectively, were larger than those of approximately 5–6 V obtained at the facade measurement points J, D, and K along the same southeast facade. At Points A and G on the opposite side, values of approximately 5.6 and 5.3 V, respectively, were also obtained, exceeding those obtained at Points H and I on the northwest facade. For JOPR, Point E at the northeastern corner exhibited an $RV_{max}$ of approximately 8.2 V, which was larger than the approximately 6.7 V obtained at Point F on the facade at the same northeastern end. In contrast, for JOFG, the value of approximately 5.6 V obtained at Point A was smaller than the approximately 7.2 V obtained at Point B on the southwest facade. Furthermore, as described in Section 2.3, the installation distances from the building exterior to the center of the loop differ between corners and facades. Consequently, the degree of magnetic-field concentration at the corners cannot be quantitatively determined solely from these comparisons of $RV_{max}$. Nevertheless, the observation of relatively large responses at the corners on the incident side is important when considering suitable installation locations for magnetic-field-based RF energy harvesting devices.

The incident field in the absence of the building exists across its entire footprint, with spatial phase variation along the arrival direction (Section 3.5). Measurable responses on the opposite side, including 5.6 and 5.3 V at A and G for JOFG and 4.2 and 3.9 V at A and C for JOPR, demonstrate that the local response is not completely suppressed by shielding. The respective contributions of the incident and reradiated magnetic fields cannot be separated from the RV alone.

Changes in the amplitude and phase distributions of the building-induced RF currents may alter both the spatial distribution of the reradiated field and its superposition with the directly incident field. Differences between incident- and rear-side responses may therefore involve constructive or destructive interference. Because the individual field amplitudes and phases were not measured, the degree of interference cannot be quantified.

The directional deviation at Point A (Section 3.1) also warrants consideration of building-scale excitation. The number and arrangement of major vertical columns differ between the southwest and northwest facades adjacent to A (Figure 2), but this structural asymmetry was common to both measurements. The shift of the JOFG maximum and minimum to smaller RA, in contrast to the JOPR maximum near 45°, cannot be explained solely by this fixed structural condition. The combination of structural asymmetry, differences in the building excitation state, and the relative amplitudes and phases of incident and reradiated fields may influence the local response direction. Its precise cause and significance relative to measurement uncertainty require further verification.

The results distinguish two interrelated aspects: the near-common magnetic-field response directions associated with the local building geometry and the signal-dependent spatial distribution of $RV_{max}$ associated with incident-field conditions and excitation of the distributed conductive structure. The building corner and facade effects are therefore directional reconstruction phenomena, not merely local voltage enhancements. Sections 3.4 and 3.5 examine this distinction in terms of building-induced RF currents and magnetic-field formation.

### 3.4. Directional Characteristics and Formation Mechanism of Reradiated Magnetic Fields

The combined directional and voltage-response results in Section 3.3 suggest that the reradiated magnetic field associated with the building may contribute substantially to the local response and may dominate under certain conditions. Figure 7 presents a conceptual model in which the conductive structure of the building is passively excited by the incident medium-wave electromagnetic field, and local horizontal magnetic fields are formed around the resulting vertical RF currents.

Medium-wave broadcast signals are predominantly vertically polarized. The incident vertical electric field $E_z$ may couple with the distributed conductive structure of the building, thereby inducing RF currents $I_z$ in vertical conductive members (Figure 7A). Columns, beams, and other metallic components are interconnected or electromagnetically coupled, without assuming electrical continuity between the west and east wings. Time variations in the incident magnetic field may also induce currents, including vertical components, through conductive paths enclosing the magnetic flux. Although the contributions of these excitation processes cannot be separated from the present measurements, the model primarily focuses on the coupling of $E_z$ to vertical conductive members.

Under the quasistatic approximation based on the Biot–Savart law [26], an azimuthal horizontal magnetic field $H_\varphi$ is formed around an RF current $I_z$ flowing through a sufficiently long, straight vertical conductor. Because the RF current alternates with time, the instantaneous direction of $H_\varphi$ also reverses periodically. However, HOOPRA used in this study measures not the sign of the magnetic field but the rectified voltage response corresponding to time variations in the magnetic flux passing through the loop plane. Furthermore, the magnetic field observed near the building is formed by the superposition of the magnetic field associated with RF currents induced in the building and the directly incident magnetic field. Consequently, the measured RA–RV characteristics are considered to depend not only on the distribution of RF currents induced in the building but also on the amplitudes, directions, and phase relationships of the incident and reradiated magnetic fields. However, the existence of phase differences among multiple magnetic-field components does not itself imply a departure from the ideal 90° separation between the maximum and minimum response directions described in Section 2.5.

Assuming a linear electromagnetic response, the magnetic field associated with RF currents induced in the building can be expressed as the superposition of magnetic fields arising from the entire RF current distribution [26,27]. However, the amplitude and phase distributions of these currents are interdependently determined through the coupling between the conductive structure distributed throughout the building and the incident electromagnetic field. Therefore, this study does not adopt an approach in which independent RF currents of known magnitudes and phases are assigned to individual columns, and the maximum response direction is explained by simply combining the magnetic-field vectors generated by these currents.

At a building corner, two facades intersect at approximately 90° and share a corner column (Figure 7B). Vertical RF currents induced in the column and adjacent conductive members generate azimuthal horizontal magnetic fields. Because the corner column belongs to both facades, excitation of their conductive structures may influence the current distribution around it. At the convex corners of electrically continuous ideal conductors, boundary conditions can alter the surface-current and field distributions, with local concentration under certain excitation conditions [32,33]. These ideal boundary conditions cannot be directly applied to a real building comprising discrete columns, beams, and reinforcing bars. Figure 7B designates the azimuthal magnetic field associated with the corner column as $H_{\varphi,\mathrm{corner}}$. The figure does not establish that this field exceeds that associated with adjacent columns or that RF currents are concentrated in the corner column; neither was directly measured.

At the measurement location on the outward bisector, the azimuthal magnetic field of a vertical current in the corner column is perpendicular to the bisector. If this component contributes substantially to the local response, the RV is maximal near RA = 45°. This directional relationship can also arise from the symmetry of the fields generated by distributed currents, without assuming that the field originates solely from the corner column.

More generally, consider the case in which the distribution of vertical RF currents near a building corner exhibits mirror symmetry with respect to the vertical plane containing the corner bisector.

Because the magnetic field generated by this current distribution transforms as an axial vector (pseudovector), the horizontal component of the reradiated magnetic field on the symmetry plane is oriented perpendicular to that plane. This direction is perpendicular to the outward bisector of the corner and corresponds to the direction normal to the loop plane of HOOPRA at RA = 45°. Therefore, when the RF current distribution near the corner is approximately symmetric and the associated reradiated magnetic field constitutes a dominant component of the observed response, the maximum response is expected to occur at RA ≈ 45°. In contrast, the superposition of the incident and reradiated magnetic fields and asymmetry in the RF current distribution around the corner may cause deviations of the measured maximum response directions from 45°. However, because the actual maximum response angles may also be influenced by measurement uncertainties and the directional characteristics of the receiving system, the asymmetry of the RF current distribution or its magnitude cannot be determined solely from deviations from 45°.

Thus, the maximum response near 45° does not require treating the two facades as independent sources of magnetic-field vectors of known magnitudes and directions. The deviation at Point A is also consistent with this interpretation when the RF current distribution is asymmetric, and the incident field contributes to the resultant field.

At the building facades, multiple vertical conductive structural members are distributed along the wall surface, and when RF currents are induced in these vertical members, azimuthal horizontal magnetic fields $H_{\varphi}$ are formed around them (Figure 7C). When vertical RF currents are distributed along a wall surface, the horizontal magnetic field near the wall is oriented parallel to the wall surface in an idealized model assuming a uniform, in-phase current distribution along the wall. In actual buildings, conductive members are discretely arranged, and the amplitudes and phases of RF currents may differ among individual members. Therefore, this directional relationship does not always hold exactly. Moreover, the exterior wall of the building cannot be regarded as an electrically continuous ideal conducting surface. In HOOPRA, at RA = 90°, the loop plane is perpendicular to the wall surface, and its normal direction is parallel to the wall surface. Therefore, when the horizontal magnetic-field component parallel to the wall surface is dominant near the facade, the maximum RV is obtained at RA

$\approx 90°$.

The common RA $\approx 90°$ response at B, D, and H, despite the absence of a major column immediately in front of HOOPRA, supports the consideration of distributed RF currents rather than the response of a single column. In particular, the persistence of this directional regularity in front of the expansion joint motivates the following idealized analysis. The observations alone do not identify RF current paths or coupling between the two wings.

To investigate the formation of magnetic fields parallel to the wall surface directly in front of an expansion joint, as at Points D and H, an idealized two-dimensional model is considered in which uniform in-phase vertical currents are distributed along the wall surface. Under the quasistatic approximation, in which retardation effects associated with electromagnetic wave propagation are neglected, the current distribution is assumed to extend infinitely both along the wall surface and in the vertical direction, with no vertical current present within the 3.6 m wide expansion joint. Let $x$ (m) denote the coordinate along the wall surface, with the origin at the center of the expansion joint; $a$ (= 1.8 m) the half-width of the expansion joint; $d$ (m, $d > 0$) the distance to the observation point along the direction normal to the wall surface; and $K$ (A/m) the amplitude of the uniform vertical surface current density. The observation point is assumed to be located directly in front of the center of the expansion joint.

According to the Biot–Savart law [26], under the approximation of an infinitely long straight current, the magnitude of the magnetic field generated at the observation point by a vertical line current $dI = K\,dx$ flowing through an infinitesimal region of width $dx$ is expressed as $K\,dx/(2\pi\sqrt{(x^2 + d^2)})$. The magnitude of the magnetic-field component parallel to the wall surface is obtained by multiplying this expression by $d/\sqrt{(x^2 + d^2)}$. In the present model, which assumes in-phase currents, the wall-parallel components have the same direction for all values of $x$, allowing their amplitudes to be summed. Therefore, the infinitesimal component of the wall-parallel magnetic field, $dH_{\parallel}$ (A/m), is given by Equation (1).

$$dH_{\parallel} = \frac{K}{2\pi} \frac{d}{x^2+d^2}\, dx \qquad (1)$$

Let $H_0$ (A/m) denote the amplitude of the wall-parallel magnetic field for a continuous, uniform current distribution in the absence of an expansion joint. Integrating Equation (1) over the entire wall surface yields Equation (2). Here, the integration formula $\int d/(x^2 + d^2)\, dx = \tan^{-1}(x/d)$ is used. The inverse tangent is expressed in radians.

$$H_0 = \frac{K}{2\pi} \int_{-\infty}^{\infty} \frac{d}{x^2+d^2}\, dx = \frac{K}{2} \tag{2}$$

In contrast, let $H_{gap}$ (A/m) denote the amplitude of the wall-parallel magnetic field when no vertical current is present in the expansion joint. Subtracting from $H_0$ the contribution of the current corresponding to the expansion joint ($-a \le x \le a$) yields Equation (3).

$$H_{gap} = H_0 - \frac{K}{2\pi} \int_{-a}^{a} \frac{d}{x^2+d^2}\, dx = \frac{K}{2} - \frac{K}{\pi} tan^{-1}(\frac{a}{d}) \tag{3}$$

Therefore, the ratio of the wall-parallel magnetic field to that without an expansion joint is expressed by Equation (4). This magnetic-field ratio is a dimensionless quantity.

$$\frac{H_{gap}}{H_0} = 1 - \frac{2}{\pi} tan^{-1}(\frac{a}{d}) \tag{4}$$

Substituting the half-width of the expansion joint, $a = 1.8$ m, and the distance from the wall surface to the center of the loop, $d = 2.4$ m, into Equation (4) yields $H_{gap}/H_0 \approx 0.59$. Therefore, in this idealized model, even when no vertical current is present within the expansion joint, approximately 60% of the wall-parallel magnetic field obtained for a continuous current distribution may be retained. Furthermore, at the observation point directly in front of the center of the expansion joint, the wall-normal magnetic-field components generated by in-phase vertical currents symmetrically distributed on both sides of the expansion joint cancel each other, whereas the wall-parallel components are added. Consequently, when the wall-parallel magnetic field constitutes a dominant component of the local magnetic-field response, the directional characteristics of the building facade effect, with the maximum response occurring at RA $\approx 90°$, may be maintained even directly in front of the expansion joint.

However, this estimate is based on the assumptions that, under the quasistatic approximation, uniform, in-phase vertical currents extend infinitely on both sides of the expansion joint and that edge effects both along the wall surface and in the vertical direction are neglected. Because the weighting function of the integral in Equation (1), $d/(x^2 + d^2)$, decreases with increasing distance along the wall surface from the center of the expansion joint, the contribution per unit width of the vertical current distribution is greater at locations relatively close to the observation point in this model. However, the effects of the finite dimensions of the actual building and the amplitude and phase distributions of RF currents require further investigation. Furthermore, a metallic expansion joint cover is installed at the actual expansion joint, and the complete absence of RF currents within the expansion joint has not been established. Moreover, the value of approximately 0.59 represents the ratio of the wall-parallel components of the reradiated magnetic field in the idealized model and does not represent the ratio of the total magnetic field, including the directly incident magnetic field, or the ratio of the rectified resonance voltage RV. Therefore, this model cannot quantitatively predict the magnitudes of $RV_{max}$ at Points D and H or the voltage difference between these two locations. The present model is intended as an illustrative model showing that, even when a discontinuity in the conductive structure exists at the expansion joint, the magnetic-field direction parallel to the wall surface may be maintained through contributions from RF currents distributed in the surrounding region.

The corner response directions in the SRC west wing (A and C) and steel-frame east wing (E and G) were similar. The same facade regularity occurred in the west wing (B and J), east wing (F, I, and K), and directly in front of the joint (D and H). These observations suggest that the local geometry is important across different structural systems and in the presence of such structural discontinuities. Therefore, the corner and facade responses can be interpreted within a common framework of passive excitation of the building, formation of vertical RF currents, and generation of azimuthal horizontal magnetic fields, with the local geometry determining the characteristic response axis when the appropriate reradiated component dominates. However, the differing response magnitudes require consideration of building-scale excitation and the associated current distributions.

The RA–RV characteristics additionally reflect the flux distribution over the finite loop aperture and the response of the receiver. The distributions depicted in Figure 7 are conceptual rather than measured RF current paths or field distributions. The $E_z$–$I_z$–$H_φ$ relationship is proposed as an electromagnetic explanation of the observed directional characteristics, rather than a uniquely identified excitation mechanism. Section 3.5 considers the same process at the scale of the entire building.

### 3.5. Passive Magnetic-Field Reconstruction Model for High-Rise Buildings

The model in Section 3.4 is now considered at two interrelated spatial scales: electromagnetic excitation of the entire building and local formation of the magnetic-field response. This distinction provides a framework for understanding why the voltage distribution varies between the broadcast signals while the directional regularity largely persists.

The first process is the building-scale excitation. The coupling of the incident vertical electric field $E_z$ and magnetic induction may form RF currents within and around the building. These currents depend on the excitation of the entire distributed conductive structure, including the columns, beams, reinforcing bars, exterior metallic components, and grounding systems, rather than solely on individual columns. Different arrival directions change the spatial phase relationships of the incident field relative to this structure and may, therefore, alter the current amplitudes, phases, and spatial distribution. This may account for the different spatial patterns of $RV_{max}$, as shown in Figure 6.

The longitudinal dimension of the building between column centerlines, approximately 75.6 m, is sufficiently small compared with the distances from the transmitters (approximately 4.36 km for JOFG and 8.18 km for JOPR). Therefore, for the incident vertical electric field $E_z$ in the absence of the building, amplitude variations arising from differences in distance from the transmitter are considered to be relatively small over the scale of the building. In contrast, a length of 75.6 m is not negligible relative to the wavelengths of medium-wave broadcast signals, and the phase of the incident electric field varies with position across the building. Here, the incident wave in the absence of the building is locally approximated as a plane wave. Let $\alpha$ denote the angle between the longitudinal direction of the building and the propagation direction of the broadcast signal, $L$ the longitudinal dimension of the building between column centerlines, and $\lambda$ the wavelength. The magnitude of the phase difference in the incident electric field between the two longitudinal ends of the building can then be geometrically estimated using Equation (5).

$$\Delta\varphi = 360^\circ \times L|\cos \alpha|/\lambda \tag{5}$$

Using the unrounded azimuths in Section 3.3 and the respective free-space wavelengths yields approximately 78° for JOPR (arrival nearly parallel to the longitudinal axis) and 25° for JOFG (arrival nearly perpendicular to it). These values are estimates for the incident field in the absence of the building, not the phase differences of the RF currents induced in it. Nevertheless, the different spatial phase distributions may influence building-scale excitation and the spatial distribution of local responses. The effects of arrival direction alone cannot be isolated because other incident-field conditions and frequencies also differ.

The second is the local-scale process, namely, the reconstruction of magnetic-field directions associated with the local geometry of the building. Even when the excitation state of the entire building differs between broadcast signals, the maximum response at the building facades occurs at RA $\approx 90°$ when the horizontal magnetic-field component parallel to the wall surface plays a principal role among the magnetic-field components associated with the vertical conductive structural members distributed along the wall. At the building corners, the maximum response occurs at RA $\approx 45°$ when the horizontal magnetic-field component nearly perpendicular to the outward bisector of the corner plays a principal role among the magnetic-field components associated with RF currents formed in the corner column and its surrounding conductive structure. In particular, the superposition of magnetic fields generated by vertical RF currents distributed along the building facades and the symmetry of the RF current distribution with respect to the vertical plane containing the corner bisector provide a physical framework for understanding these directional regularities. However, it has not been confirmed that the actual RF current distribution satisfies these idealized conditions.

The coexistence of common directional regularities and different voltage distributions in Figure 6 supports this two-scale interpretation. The maximum direction at H and I remained near 90°, despite the small JOFG responses, and the same directional regularity was maintained at locations without columns immediately facing the loop and at the expansion joint. In the model, the excitation state of the entire building influences the spatial pattern of the response magnitudes, whereas local geometry is associated with the principal response axes. The two processes are interrelated and not independent.

As described in Section 2.2, the building height of approximately 58.5 m corresponds to approximately 0.17–0.18 times the wavelengths of the two broadcast signals, and the building cannot be regarded as an electromagnetically negligible structure in the medium-wave band. However, an actual building is not a simple single vertical conductor but a complex distributed structure comprising numerous columns, beams, reinforcing bars, and other conductive members. Therefore, it is inappropriate to explain the responses observed in this study using a simple self-resonance model, such as that of a single quarter-wavelength monopole antenna installed over an ideal ground plane. Moreover, the electromagnetic resonance state of the entire building and the RF current distribution within it cannot be determined solely from the relationship between the building height and the wavelength. However, this does not exclude the possibility of resonant responses at particular frequencies within the conductive structure of the building. In this study, the building is regarded as a passive distributed electromagnetic structure comprising numerous conductive structural members excited by the incident electromagnetic field, taking into account the electrical connections and mutual electromagnetic coupling between individual members, as well as the excitation state of the entire building.

As described in Section 2.1, the lightning protection documents show no direct electrical connection between the two wings, and continuity through the SUS304 joint cover remains unverified. Even without DC continuity, capacitive coupling and mutual induction may occur at medium-wave frequencies. Thus, electromagnetic interaction involving the building as a whole is possible without assuming a single electrically continuous framework.

Furthermore, the RF impedances and current distributions at individual connections at frequencies of 864–927 kHz, the distribution of currents among structural steel columns, reinforcing bars, and exterior metallic components, and the current return paths involving the foundations, grounding systems, other structural members, and displacement currents cannot be determined from the present measurements. Moreover, excitation by the vertical electric field $E_z$ and induction arising from time variations in the incident magnetic field represent different perspectives on the interaction between the incident electromagnetic field and the conductive structure of the building, and their individual contributions cannot be determined from the measurements presented in this study. These aspects require verification through measurements of RF currents in conductive structural members and numerical electromagnetic analyses that consider the structural and grounding conditions of the building.

The total local magnetic field includes the reradiated component (the scattered magnetic field,

including near-field components) superimposed on the incident field that would exist in the absence of the building. The RA–RV measurements do not resolve the amplitudes, phases, or spatial distributions of these components separately. Systematic measurements at different distances and numerical electromagnetic analyses are required to further verify the proposed mechanism.

Based on the above results, this study regards a high-rise building not merely as a boundary that causes reflection, absorption, or shielding of incident medium-wave broadcast signals but as a “passive magnetic-field reconstruction structure” that modifies the magnitude and direction of the surrounding local magnetic fields through passive coupling between the incident electromagnetic field and conductive structural members distributed throughout the building. From an electromagnetic perspective, these processes fall within the framework of interactions between incident electromagnetic fields and conductive structures and electromagnetic scattering, governed by Maxwell's equations [26,27]. The present model conceptually relates the electromagnetic excitation of the entire building to local magnetic-field formation described using the quasistatic approximation based on the Biot–Savart law; it does not constitute a quantitative solution of the electromagnetic fields throughout the building using a quasistatic approximation. The distinctive feature of the passive magnetic-field reconstruction model proposed in this study is its focus on the relationship between building-scale excitation and local-scale magnetic-field formation, providing a unified interpretation of the differences in the spatial distributions of response magnitudes associated with the arrival directions of broadcast signals and common directional regularities corresponding to the local geometry of the building.

### 3.6. Implications for RF Energy Harvesting Performance

For medium-wave RF energy harvesting in urban environments, the distance from the transmitter and transmission power are insufficient to predict the voltage response. Even near a single building, the measured RV varied markedly with antenna position and rotation angle.

The results provide a basic orientation guideline under the investigated conditions: place the loop plane perpendicular to the wall at a facade (RA $\approx 90°$) and along the outward bisector at a corner (RA $\approx 45°$), while allowing for local deviations such as Point A for JOFG. As shown in Section 3.3, following the transmitter azimuth alone would orient the antenna close to its measured minimum at B and F for JOFG and at D, H, I, J, and K for JOPR.

The choice of installation location is distinct from that of orientation. Locations with relatively high $\mathrm{RV}_{\mathrm{max}}$ can be identified from spatial response maps, such as Figure 6, and the loop orientation can then be optimized using the local directional characteristics. The incident-side corners are promising locations, with E giving the highest $\mathrm{RV}_{\mathrm{max}}$ for both signals. However, not all corners outperform facade locations; optimal placement depends on the target signal and building structure.

Even on the opposite side of the building, corner responses of 3.9–5.6 V were obtained. Thus, locations providing large harvested voltages are not necessarily limited to the side facing the transmitter or the central portion of that facade. The building should be considered as a passive electromagnetic structure that modifies local response directions and magnitudes, not merely as an obstruction.

It should be noted that the RV used in this study is the open-circuit output voltage obtained through an LC resonant circuit and a rectifier circuit, and is not necessarily linearly proportional to the magnetic-field strength. Therefore, differences in $\mathrm{RV}_{\mathrm{max}}$ cannot be directly converted into ratios of magnetic-field strength or available electrical power. Furthermore, when an external load is connected, the effective Q factor of the receiving circuit and the operating conditions of the rectifier circuit change. Consequently, the installation location and antenna orientation providing the maximum RV under open-circuit conditions do not necessarily coincide with the conditions that maximize the power delivered to the load. In addition, the harvested voltage is an important quantity when considering the startup conditions of electronic circuits utilizing the rectified voltage and the operating conditions of energy storage circuits. To quantitatively evaluate the actual power delivery performance, it is necessary to measure the output voltage, output current, and delivered power under specified load conditions and examine the matching conditions between the load and receiving circuit.

Comparisons across building types and installation distances, along with loaded measurements, are required to establish the applicability of these guidelines.

As a preliminary investigation, magnetic-field responses were examined in the first-basement-level pit of the west wing using HOOPRA tuned to JOFG at 927 kHz. At a location approximately 1 m from the concave corner corresponding to Point A, the RV was 4 mV or less at all rotation angles, and neither a red nor a white LED illuminated. The pit is enclosed by reinforced walls, with a conductive arrangement that is substantially different from that above ground. RF currents in the aboveground vertical members may be redistributed into the underground reinforcement and grounding systems, thereby weakening the local magnetic field. In contrast, a red LED illuminated immediately beyond the door from the pit to the utility tunnel, directly below Point C, approximately 3 m below the ground. Given the aboveground $RV_{max}$ of approximately 8.6 V at C, the RF currents associated with the vertical conductive members at this corner and their reradiated magnetic fields may have contributed to the underground response. Thus, the influence of aboveground magnetic-field reconstruction may extend into underground spaces. This is a preliminary observation and does not confirm the corner directional regularity underground. The observation was made with the building electrical systems operating normally; persistence during a power outage has not yet been verified. The potential use of medium-wave broadcast energy in underground spaces without solar energy, including applications for disaster-related information transmission, warrants further study. The propagation paths and contributions of the building structures, wiring, and piping will be investigated separately.

## 4. Conclusion

The directional characteristics of medium-wave magnetic-field responses around a 13-story high-rise building were investigated using HOOPRA with an 80 cm diameter loop antenna. Measurements at four corners and seven facade locations for two broadcast signals (JOFG, 927 kHz; JOPR, 864 kHz; both 5 kW) revealed near-common directional regularities despite different arrival directions: RV was maximal near $RA = 45°$ at corners and $RA = 90°$ at facades, except at Point A for JOFG (approximately 30°). The principal horizontal magnetic-field response axes were nearly perpendicular to the outward corner bisectors and parallel to the facades, respectively. These phenomena were termed the building corner effect and building facade effect.

At each measurement point, the observed maximum differed substantially from the direct-wave prediction for at least one signal. For JOFG, $RV_{max}$ reached 8.9 V, compared with approximately 1.6 V estimated for an open environment at the same transmitter distance. Although the comparison involves different measurement conditions and the voltage ratio is not a magnetic-field enhancement factor, the directional departures and large voltage responses together suggest a substantial contribution from the building-induced magnetic fields.

The spatial distributions of $RV_{max}$ differed between the two signals, with relatively large responses at incident-side corners for both. Point E exhibited the largest $RV_{max}$ for both JOFG (8.9 V) and JOPR (8.2 V). In contrast, small JOFG responses at H and I retained the same facade directional regularity. Thus, the effects describe reconstruction of response directions rather than simply enhancement of voltage.

The observations were interpreted in terms of two interrelated spatial scales: building-scale excitation, potentially influencing the spatial distribution of response magnitudes, and local-scale magnetic-field formation associated with the geometry of corners and facades. The effects of the arrival direction on the magnitudes cannot be isolated from the differences in frequency and other incident-field conditions.

The proposed passive magnetic-field reconstruction model connects the excitation of the distributed conductive structure primarily by the incident vertical electric field $E_z$ to the possible formation of vertical RF currents $I_z$ and associated azimuthal magnetic fields $H_\varphi$. Distributed currents along facades can produce wall-parallel fields, whereas mirror symmetry of the current distribution around a corner produces a horizontal field perpendicular to the bisector. These mechanisms are consistent with the measured directional regularities; magnetic induction is not excluded.

The deviation at Point A may involve structural asymmetry, building-scale excitation, and superposition of incident and reradiated fields; its precise cause remains unverified. The RF current paths, amplitudes, and phases were not directly measured. Therefore, the model is conceptual rather than a quantitative reconstruction of the actual current and magnetic-field distributions.

The distinctive contribution of this study is the identification of geometry-dependent directional regularities in an actual high-rise building and their interpretation, together with signal-dependent spatial voltage distributions. High-rise buildings may act as passive magnetic-field reconstruction structures within the established framework of electromagnetic scattering.

For RF energy harvesting, both the installation location and loop orientation are important. Incident-side corners are promising locations, and the local geometry provides a basic orientation guideline: perpendicular to the facade or along the corner bisector. Because RV is a rectified open-circuit voltage, loaded measurements are needed to establish the conditions that maximize the delivered power.

Preliminary underground observations, including red LED illumination approximately 3 m below Point C, suggest that building-associated magnetic-field reconstruction may extend into underground spaces. Neither the corner directional regularity nor operation during a power outage has been verified at that location. The roles of the structural members, wiring, and piping require separate investigations.

Future work should include direct measurements of the induced RF currents and magnetic-field amplitude and phase, continuous facade measurements near structural joints, systematic variation of antenna distance, comparisons across additional signal directions and building structures, and numerical electromagnetic analyses incorporating electrical connections, grounding, and inter-member coupling. Loaded power measurements and underground studies will help establish the applicability of the model and the potential for improving urban RF energy harvesting.

## Acknowledgements

The author thanks the facilities management staff of the University of Fukui for providing the design drawings of General Research Building I. The author also thanks his wife, Naoko Shoji, for her assistance with the field measurements. This work was supported by JSPS KAKENHI Grant Number JP24K15388.

## Conflict of Interest

The author declares no conflict of interest.

## Data Availability Statement

The data that support the findings of this study are available from the corresponding author upon reasonable request.

# Figure Legends

**Figure 1. Spatial relationships among the building under investigation, measurement points, and transmitting stations.**

(a) Plan view of the measurement points (north upward): corners A, C, E, and G and facades B, D, F, H, I, J, and K. The sides A–C, C–E, E–G, and G–A are southwest, southeast, northeast, and northwest facades, respectively. The lower schematics define the loop rotation angle RA ($\theta$). At corners, RA = 0° is parallel to the left wall when facing the corner, and RA = 45° follows the outward bisector. At facades, RA = 0° is parallel to the wall and RA = 90° is perpendicular. Positive rotation is clockwise viewed from above. The corner and facade distances to the nearest loop edge are 2.5 and 2.0 m, respectively, in the orientations shown (2.9 and 2.4 m to the loop center).

(b) Geographical relationship between the building under investigation on the Bunkyo Campus of the University of Fukui and the two medium-wave broadcast transmitting stations. The transmitting station of NHK Fukui Radio 1 (JOFG, 927 kHz, 5 kW) is located approximately 4.36 km south-southeast of the building, whereas the transmitting station for the AM radio broadcast of the Fukui Broadcasting Corporation (FBC) (JOPR, 864 kHz, 5 kW) is located approximately 8.18 km northeast of the building.

**Figure 2. Exterior appearance and three-dimensional model of General Research Building I investigated in this study.**

A: Exterior appearance of General Research Building I, viewed from the southwest. The building is a 13-story structure with a height of approximately 58.5 m, consisting of a steel-reinforced concrete west wing (existing building) and a steel-frame east wing (extension). The facade facing the viewer in the photograph is the southwest facade (with Point A at the near-left corner and Point C at the near-right corner), and the facade on the left is the northwest facade. B: Oblique front view of the three-dimensional model. C: Side view. D: Rear view.

**Figure 3. Measurement configurations using HOOPRA around the building under investigation.**

A–F: Representative HOOPRA configurations at corners and facades. The 80 cm diameter vertical loop was rotated about the Z-axis with standardized location and angular reference for each measurement geometry. G: Complete system comprising the loop, rotation mechanism, magnetic angle sensor, and data logger. The rotation angle RA and rectified open-circuit resonance voltage RV were recorded simultaneously.

**Figure 4. Rotation-angle dependence of the resonance voltage RV for JOFG at 927 kHz.**

RA–RV characteristics at all 11 measurement points for JOFG (927 kHz). The horizontal and vertical ranges are 0°–180° and 0–10 V, respectively. Corner maxima occur near 45°, except at A (approximately 30°), and facade maxima occur near 90°. The minimum responses generally occur approximately 90° from the maxima.

**Figure 5. Rotation-angle dependence of the resonance voltage RV for JOPR at 864 kHz.**

RA–RV characteristics at all 11 measurement points for JOPR (864 kHz). Axes and panel arrangement are identical to Figure 4. Corner maxima occur near 45° and facade maxima near 90°, with minima approximately 90° from the maxima. The similarity to Figure 4 is noteworthy given the different signal arrival directions.

**Figure 6. Spatial distributions of maximum resonance voltage $\mathbf{RV_{max}}$ around the building under investigation.**

A: JOFG (927 kHz); B: JOPR (864 kHz). Green markers indicate the measurement points. Semitransparent circles show $\mathrm{RV_{max}}$ over RA = 0°–180°; red and blue denote JOFG and JOPR, respectively. The circle areas are proportional to $\mathrm{RV_{max}}$ (radii proportional to its square root) using the same scale without normalization. The lower panel shows the area scale, and the arrows indicate the arrival directions.

Because the incident field strengths differ between signals, the figure compares spatial patterns within each signal, not absolute magnetic-field strength or cross-frequency enhancement. The values are rectified open-circuit voltages, not field-strength measurements. The incident-side corners exhibit relatively large $\mathrm{RV_{max}}$, and E yields the largest value for each signal.

**Figure 7. Conceptual model of passive magnetic-field reconstruction around a high-rise building.**

The model links the electromagnetic excitation of the entire building to local magnetic-field formation at the facades and corners.

A: Schematic representation of the possible formation of RF currents $I_z$ in vertical conductive structural members distributed within and around a 13-story building with a height of approximately 58.5 m, as its distributed conductive structure is passively excited primarily through coupling with the vertical electric-field component $E_z$ of incident medium-wave broadcast signals. The arrows representing $E_z$ schematically indicate the direction of the vertical electric field rather than the propagation direction of the electromagnetic waves. Induction arising from time variations in the incident magnetic field may also contribute to the formation of RF currents; however, this panel schematically illustrates the excitation process primarily involving coupling with the vertical electric field $E_z$.

B: Schematic top view of a building corner. When RF currents $I_z$ are formed in the corner column shared by two mutually perpendicular building facades and in adjacent vertical conductive structural members, azimuthal horizontal magnetic fields $H_\varphi$ are formed around these members. In this panel, the azimuthal magnetic field associated with the corner column is schematically represented as $H_{\varphi,\mathrm{corner}}$. When the RF current distribution and the electromagnetic boundary conditions involved in magnetic-field formation exhibit mirror symmetry with respect to the vertical plane containing the corner bisector, the horizontal component of the magnetic field associated with the current distribution is oriented perpendicular to the bisector at points on the symmetry plane. This directional relationship is consistent with the common directional characteristics observed at building corners (building corner effect).

C: Schematic top view of a building facade. When RF currents $I_z$ are formed in the vertical conductive structural members distributed along the building facade, azimuthal horizontal magnetic fields $H_\varphi$ are formed around the respective members. When the conductive structure of the entire building is passively excited and the magnetic fields generated by vertical RF currents distributed along the wall surface are superimposed, the horizontal magnetic-field component parallel to the wall surface may become dominant near the facade. The schematic does not treat the currents in individual columns as independent current sources of known magnitudes but illustrates the relationship between distributed RF currents associated with the excitation of the entire building and local magnetic fields.

The current and field distributions are conceptual and not direct measurements. Field depictions do not quantify the relative strengths of the fields associated with individual members. Actual responses include both incident and reradiated magnetic fields. The schematics are not to scale.

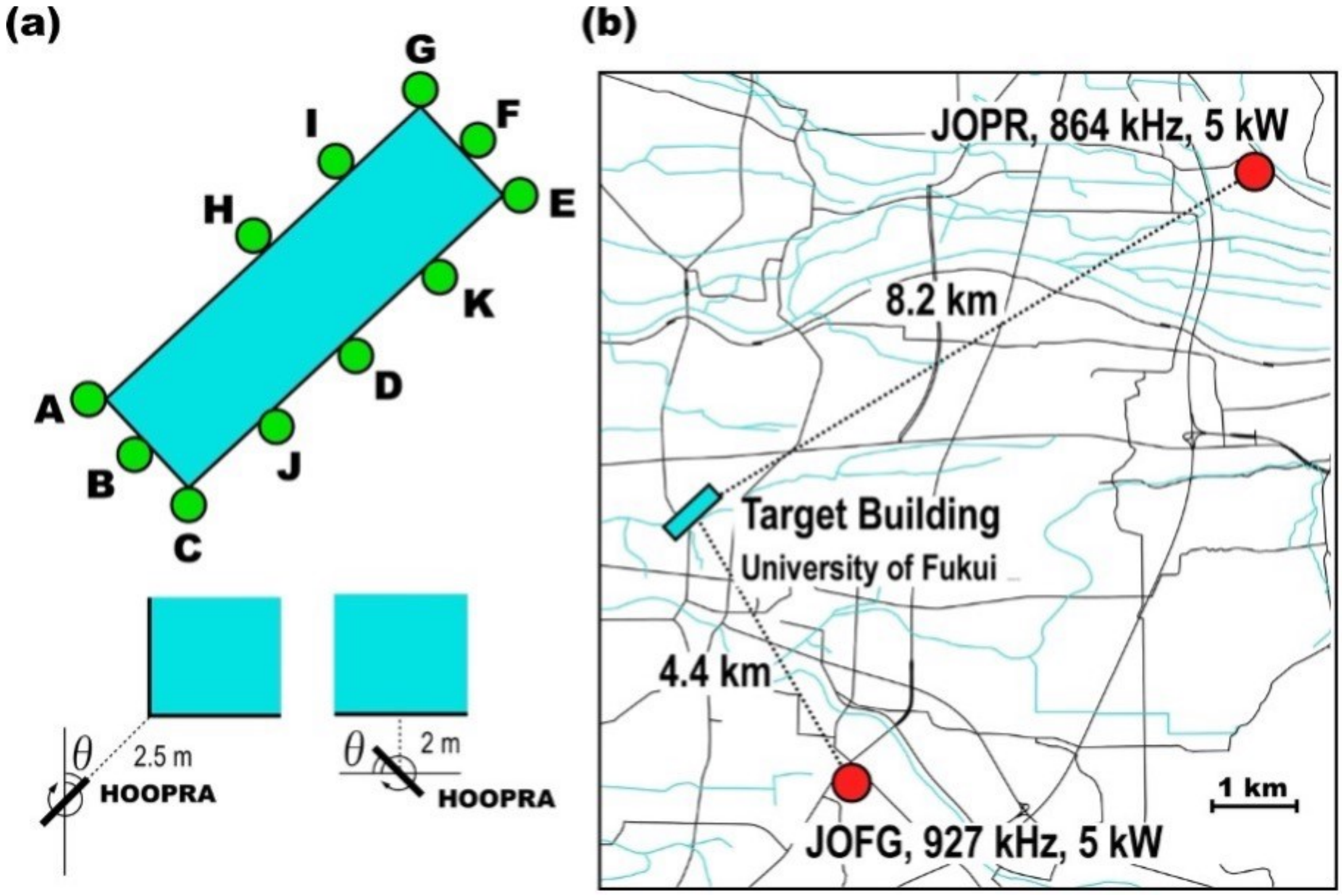

Figure 1

Eiichi Shoji

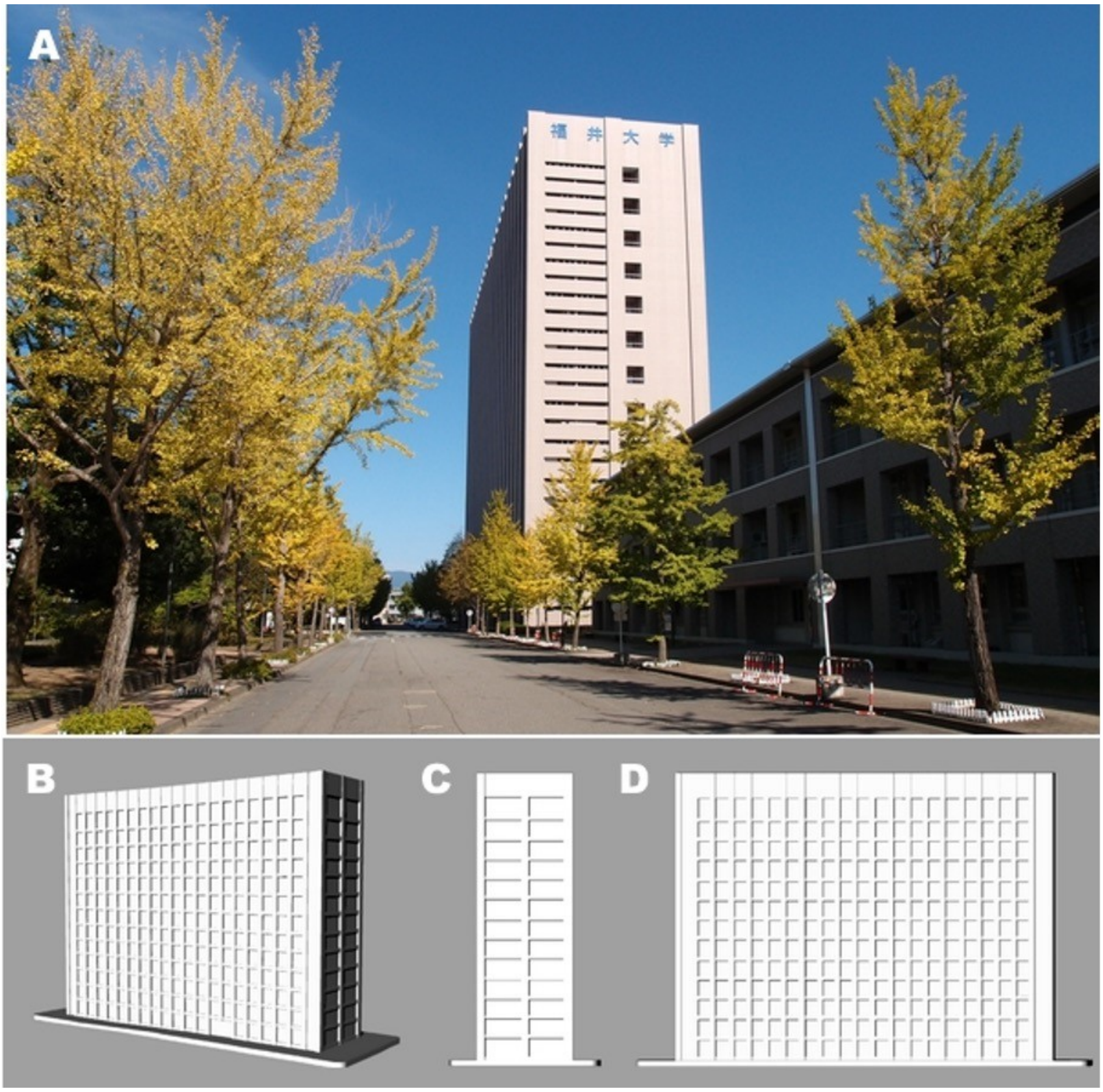

Figure 2

Eiichi Shoji

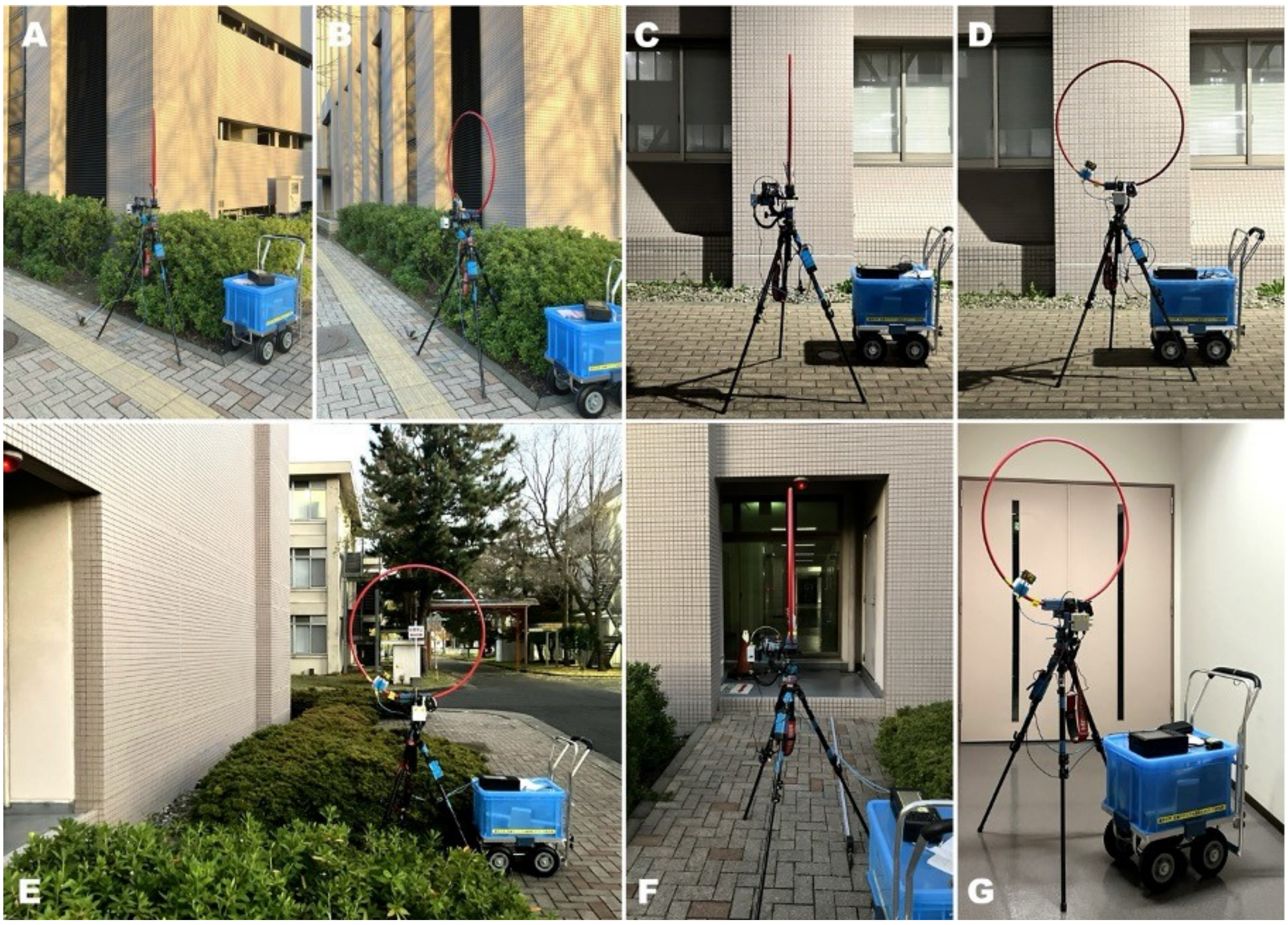

Figure 3

Eiichi Shoji

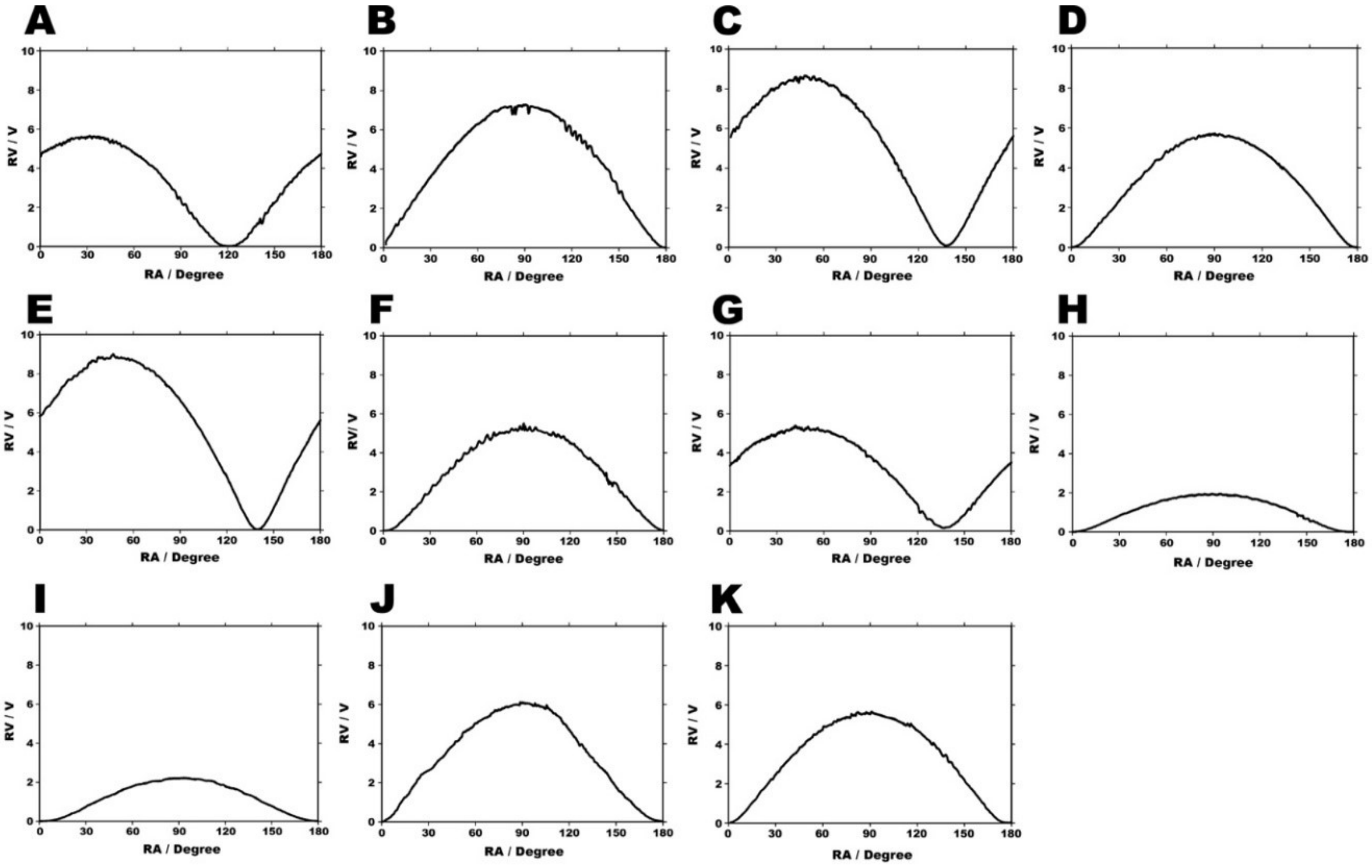

Figure 4

Eiichi Shoji

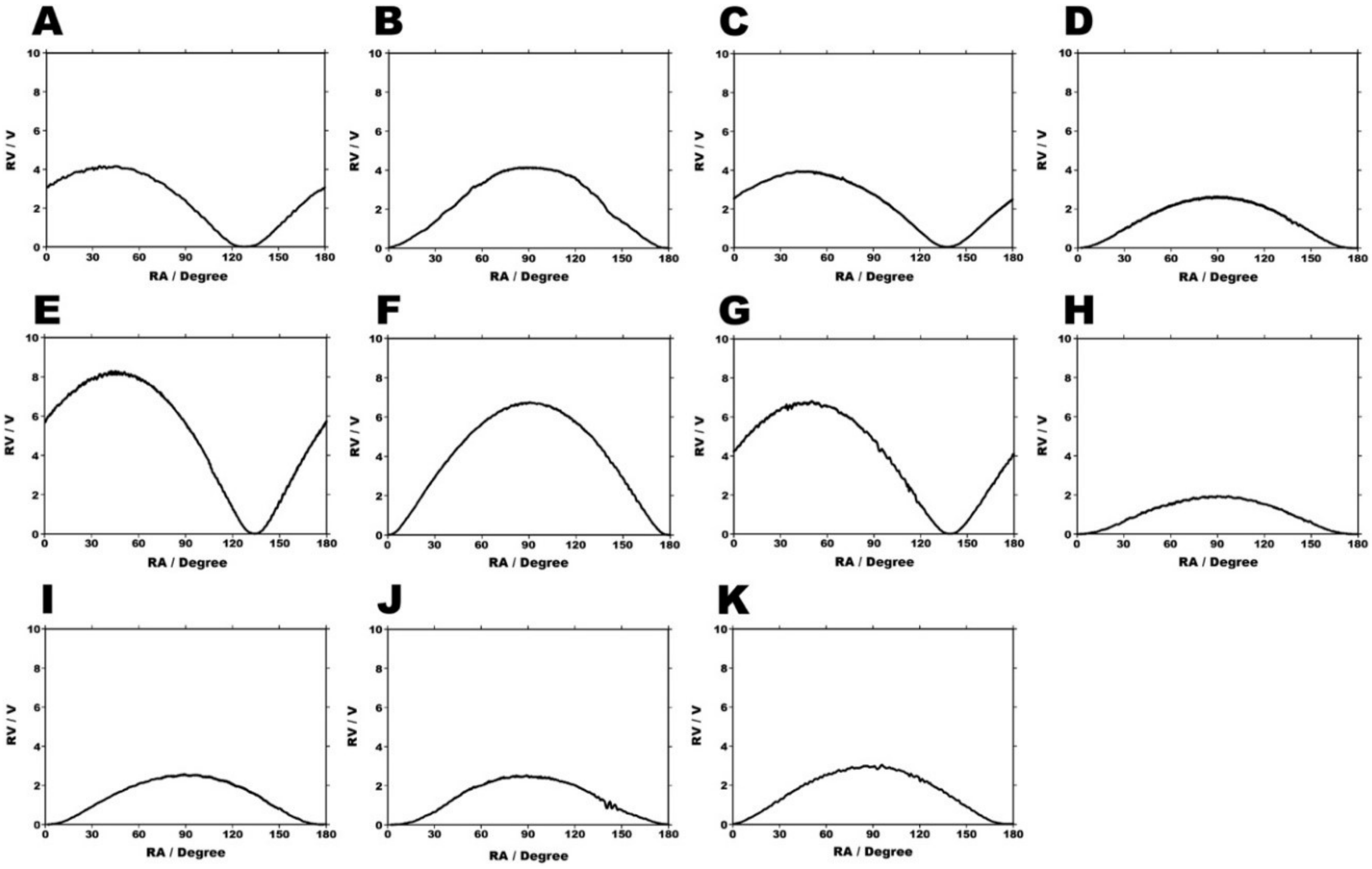

Figure 5

Eiichi Shoji

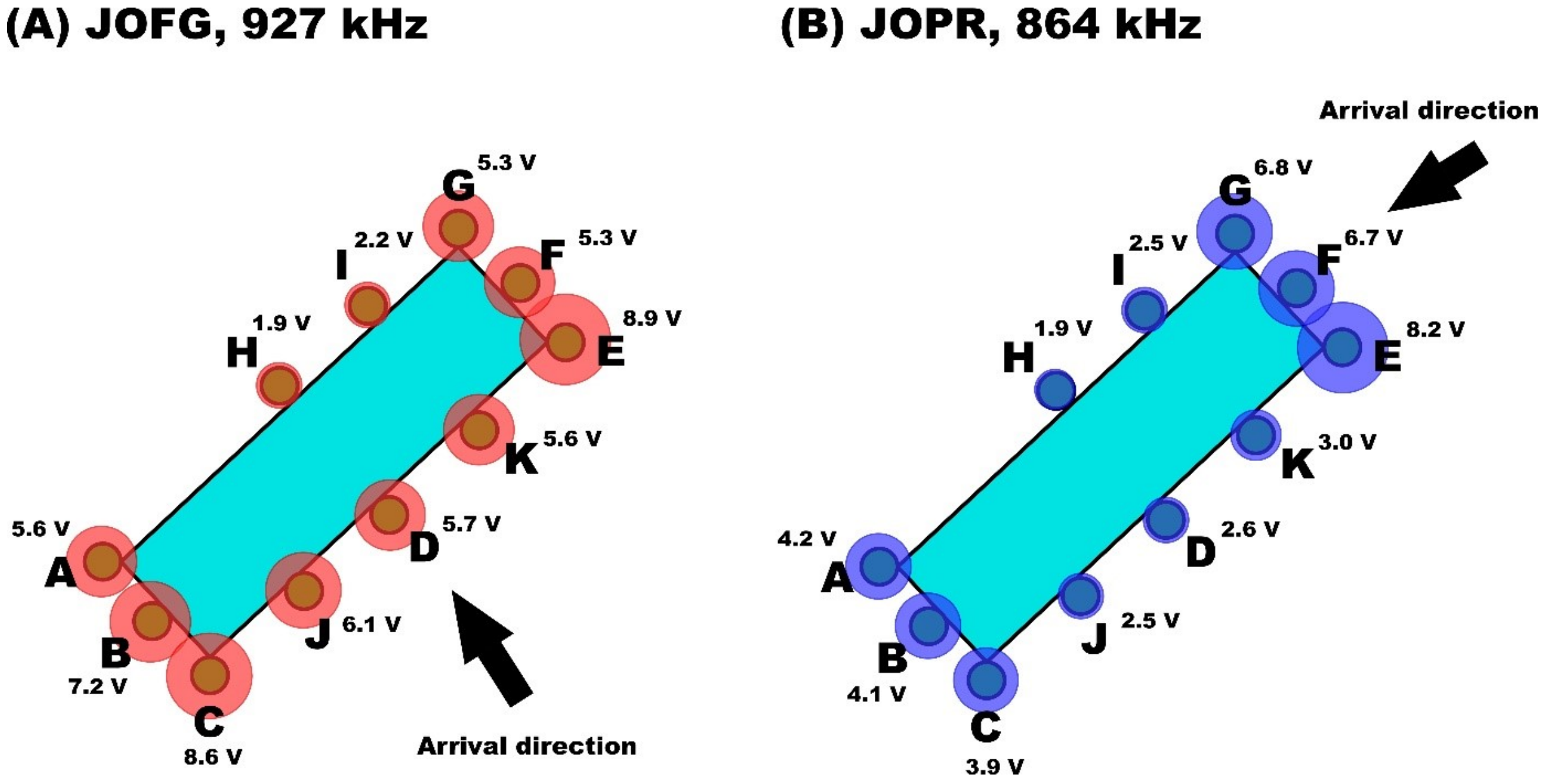

Figure 6

Eiichi Shoji

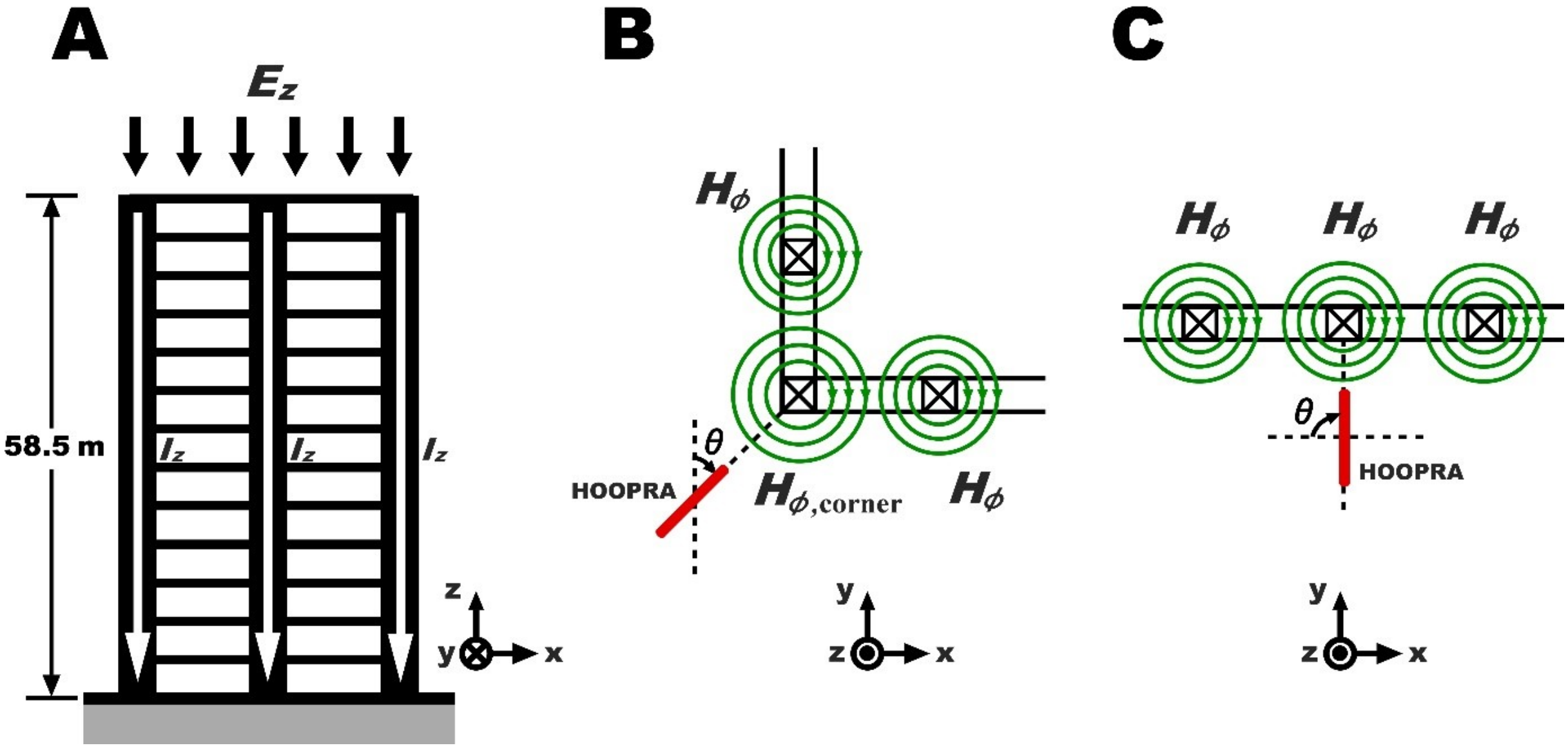

Figure 7

Eiichi Shoji

## References

[1] H. J. Visser and R. J. M. Vullers, “RF Energy Harvesting and Transport for Wireless Sensor Network Applications: Principles and Requirements,” Proc. IEEE, 101(6), 1410–1423 (2013). DOI: 10.1109/JPROC.2013.2250891

[2] X. Lu, P. Wang, D. Niyato, D. I. Kim, and Z. Han, “Wireless Networks With RF Energy Harvesting: A Contemporary Survey,” IEEE Commun. Surv. Tutorials, 17(2), 757–789 (2015). DOI: 10.1109/COMST.2014.2368999

[3] J. A. Hagerty, F. B. Helmbrecht, W. H. McCalpin, R. Zane, and Z. B. Popović, “Recycling Ambient Microwave Energy With Broad-Band Rectenna Arrays,” IEEE Trans. Microw. Theory Tech., 52(3), 1014–1024 (2004). DOI: 10.1109/TMTT.2004.823585

[4] M. Piñuela, P. D. Mitcheson, and S. Lucyszyn, “Ambient RF Energy Harvesting in Urban and Semi-Urban Environments,” IEEE Trans. Microw. Theory Tech., 61(7), 2715–2726 (2013). DOI: 10.1109/TMTT.2013.2262687

[5] K. R. Sadagopan, J. Kang, Y. Ramadass, and A. Natarajan, “A cm-Scale 2.4-GHz Wireless Energy Harvester With NanoWatt Boost Converter and Antenna-Rectifier Resonance for WiFi Powering of Sensor Nodes,” IEEE J. Solid-State Circuits, 53(12), 3396–3406 (2018). DOI: 10.1109/JSSC.2018.2875465

[6] E. Shoji, “Development and Performance of a Battery-Free Disaster Prevention Radio ‘HOOPRA’ Using the Energy Harvested from Radio Waves,” J. Disaster Res., 11(3), 593–598 (2016). DOI: 10.20965/jdr.2016.p0593

[7] E. Shoji, “Significance of Medium-Wave AM Radio Broadcasting for Enhanced Disaster Resilience in Japan: A Case Study in the Kanto Region and Fukui Using Nonpowered Hoop-Shaped Radio,” J. Disaster Res., 18(6), 666–673 (2023). DOI: 10.20965/jdr.2023.p0666

[8] E. Shoji, “Magnetic Field Type Flexible Energy Harvester,” Japanese Patent JP7391301B2 (2023).

[9] E. Shoji, “Radio Wave Power Generation Device,” Japanese Patent JP7749214B2 (2025).

[10] E. Shoji, “Multi-Loop Antenna and Loop-Antenna-Type Battery-Free Radio,” Japanese Patent JP7761258B2 (2025).

[11] E. Shoji, “New Insights into Radio Wave Energy Harvesting across Wide Geographical Ranges Harnessing Medium-Wave Radio Broadcasting Infrastructure,” Energy Technol., 12(1), 2300604 (2024). DOI: 10.1002/ente.202300604

[12] J. Zenneck, “Über die Fortpflanzung ebener elektromagnetischer Wellen längs einer ebenen Leiterfläche und ihre Beziehung zur drahtlosen Telegraphie,” Ann. Phys., 328(10), 846–866 (1907). DOI: 10.1002/andp.19073281003

[13] A. Sommerfeld, “Über die Ausbreitung der Wellen in der drahtlosen Telegraphie,” Ann. Phys., 333(4), 665–736 (1909). DOI: 10.1002/andp.19093330402

[14] K. A. Norton, “The Propagation of Radio Waves over the Surface of the Earth and in the Upper Atmosphere,” Proc. IRE, 24(10), 1367–1387 (1936). DOI: 10.1109/JRPROC.1936.227360

[15] K. A. Norton, “The Propagation of Radio Waves over the Surface of the Earth and in the Upper Atmosphere,” Proc. IRE, 25(9), 1203–1236 (1937). DOI: 10.1109/JRPROC.1937.228544

[16] K. A. Norton, “The Calculation of Ground-Wave Field Intensity over a Finitely Conducting Spherical Earth,” Proc. IRE, 29(12), 623–639 (1941). DOI: 10.1109/JRPROC.1941.233636

[17] J. R. Wait, Electromagnetic Waves in Stratified Media, Rev. ed., Pergamon Press, Oxford, 1970. ISBN 0-08-006636-4.

[18] R. W. P. King, M. Owens, and T. T. Wu, Lateral Electromagnetic Waves: Theory and Applications to Communications, Geophysical Exploration, and Remote Sensing, Springer, 1992. DOI: 10.1007/978-1-4613-9174-6

[19] International Telecommunication Union (ITU), Handbook: Ground Wave Propagation, ITU-R, Geneva, 2014. https://www.itu.int/pub/R-HDB-59-2014/en

[20] International Telecommunication Union (ITU), Ground-Wave Propagation Prediction Method for Frequencies between 10 kHz and 30 MHz, Recommendation ITU-R P.368-10, 2022. https://www.itu.int/rec/R-REC-P.368-10-202208-I/en

[21] C. W. Trueman and S. J. Kubina, “Numerical Computation of the Reradiation from Power Lines at MF Frequencies,” IEEE Trans. Broadcast., BC-27(2), 39–45 (1981). DOI: 10.1109/TBC.1981.266402

[22] M. A. Tilston and K. G. Balmain, “Medium Frequency Reradiation from a Steel Tower Power Line with and without a Detuner,” IEEE Trans. Broadcast., BC-30(1), 17–26 (1984). DOI: 10.1109/TBC.1984.266512

[23] S. J. Kavanagh and K. G. Balmain, “Highrise Building Reradiation and Detuning at MF,” IEEE Trans. Broadcast., BC-30(1), 8–16 (1984). DOI: 10.1109/TBC.1984.266511

[24] J. S. Seybold, Introduction to RF Propagation, John Wiley & Sons, 2005. DOI: 10.1002/0471743690

[25] H. L. Bertoni, Radio Propagation for Modern Wireless Systems, Prentice Hall PTR, 2000. ISBN 0-13-026373-7.

[26] D. J. Griffiths, Introduction to Electrodynamics, 5th ed., Cambridge University Press, 2023. https://doi.org/10.1017/9781009397735 (Chs. 5, 7).

[27] C. A. Balanis, Balanis’ Advanced Engineering Electromagnetics, 3rd ed., John Wiley & Sons, 2024. ISBN 978-1-394-18001-1 (Chs. 1, 6).

[28] E. Shoji, “Subsurface Propagation Characteristics of Medium-Wave Electromagnetic Fields Revealed by Measurements in the Nanatsuo-Guchi Quarry: Conceptual Framework of the Subground Wave and the Rainfall Model,” Radio Sci., 61, e2026RS008747 (2026). DOI: 10.1029/2026RS008747

[29] C. A. Balanis, Antenna Theory: Analysis and Design, 4th ed., John Wiley & Sons, 2016. ISBN 978-1-118-64206-1 (Ch. 5).

[30] Y. Huang and K. Boyle, Antennas: From Theory to Practice, John Wiley & Sons, 2008. DOI: 10.1002/9780470772911

[31] J. D. Kraus and R. J. Marhefka, Antennas for All Applications, 3rd ed., McGraw-Hill, 2002.

ISBN 0-07-232103-2.

[32] J. Meixner, “The Behavior of Electromagnetic Fields at Edges,” IEEE Trans. Antennas Propag., 20(4), 442–446 (1972). DOI: 10.1109/TAP.1972.1140243

[33] J. van Bladel, Singular Electromagnetic Fields and Sources, Clarendon Press, Oxford, 1991. ISBN 0-19-856200-4.

# Table of Contents

Around a high-rise building, a loop-antenna RF energy harvester responds most strongly with its loop along the outward bisector at corners and perpendicular to the wall at facades, regardless of the arrival direction of medium-wave broadcast signals. These building corner and facade effects, together with large voltages at incident-side corners, guide antenna placement for urban energy harvesting.

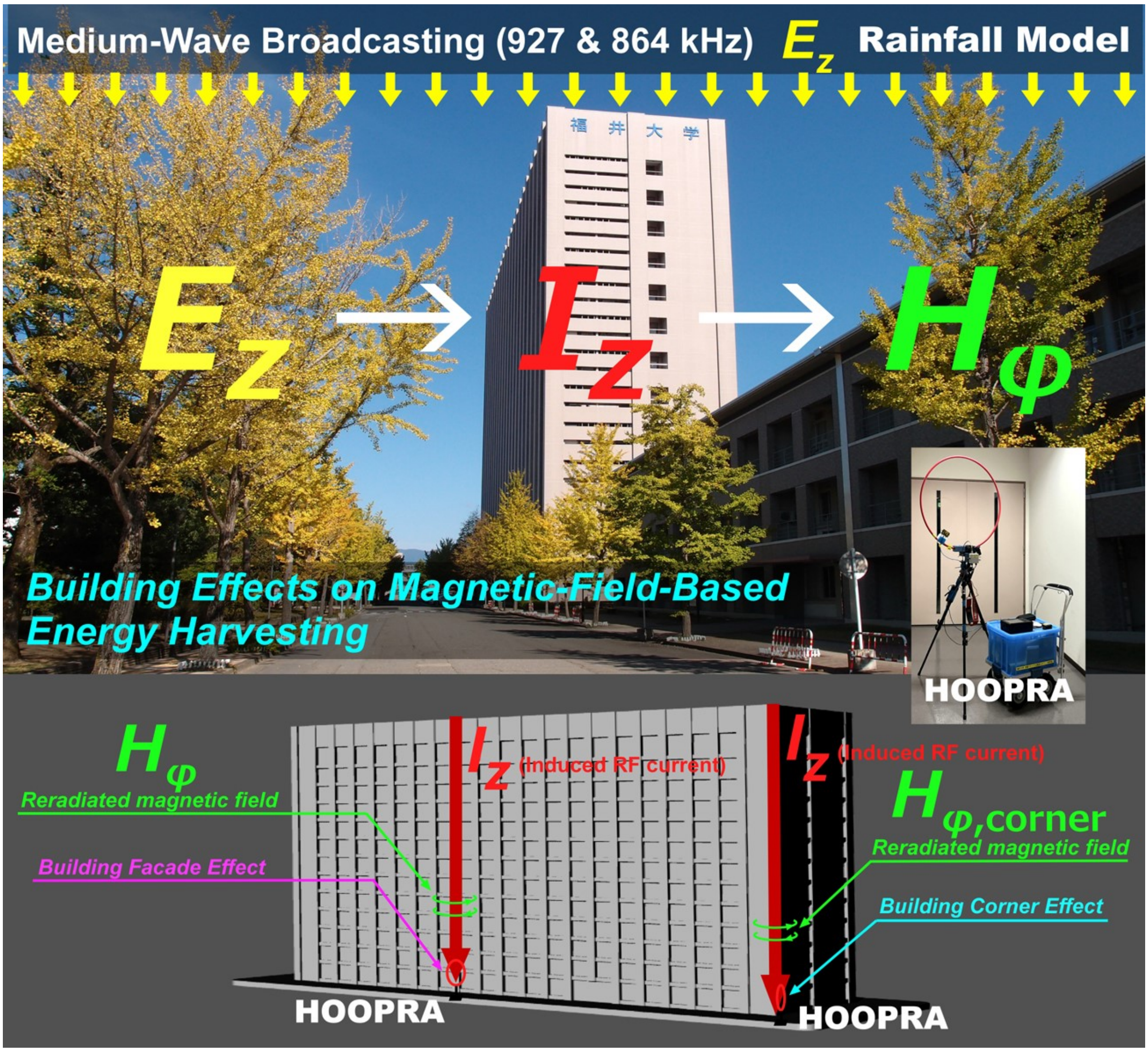